\documentclass[conference]{IEEEtran}
\IEEEoverridecommandlockouts
\usepackage[T1]{fontenc}
\usepackage{newtxtext,newtxmath}
\usepackage{amsmath}
\usepackage{graphicx}
\usepackage{booktabs}
\usepackage{array}
\usepackage{tabularx}
\usepackage{url}
\usepackage{microtype}
\usepackage{balance}
\usepackage{cite}
\usepackage{enumitem}
\usepackage[hidelinks]{hyperref}
\setlist{nosep,leftmargin=*}
\renewcommand{\arraystretch}{1.05}
\title{Verifiable Task Lifecycles for Autonomous Economic Agents Using Distributed Ledgers}

\author{\IEEEauthorblockN{Felix Härer}\\\IEEEauthorblockA{
\textit{Center for Digital Trust FHNW} \\
\textit{University of Applied Sciences and Arts Northwestern Switzerland} \\
Dornacherstrasse 394, Basel, Switzerland \\
felix.haerer@fhnw.ch
}
}

\begin{document}
\maketitle
\begin{abstract}
Autonomous agents select services and perform economic actions within delegated tasks. Existing protocols support individual payments and service calls, but do not by themselves ensure that purchases remain consistent with a delegated task or make its recorded history independently verifiable. This paper proposes a DLT-backed lifecycle that relates delegated intent, runtime-selected actions, payments, and evidence within a persistent task instance. A lifecycle controller evaluates proposed actions against delegated constraints and previous results. An independent verifier reconstructs the recorded history from DLT state and committed off-chain artifacts, checks bindings and transition order, and re-evaluates admission under the committed policy. The approach is formalized and implemented with an LLM planner and x402 payments on Base Sepolia. The evaluation demonstrates task-level control of autonomous economic interactions, permitting alternative service purchases after insufficient results and preventing redundant or post-completion actions. Independent verification further detects policy violations that are not revealed by structural consistency checks. Measurements characterize transaction overhead, and integration with an independently operated x402 service demonstrates interoperability. A separate live payment test validates x402 requirements before signing and independently verifies an ERC-20 transfer. The approach combines runtime service selection with task-level economic control and independently verifiable recorded decisions across trust boundaries.
\end{abstract}

\section{Introduction}\label{i.-introduction}

Autonomous agents combine language-model reasoning, tool use, and economic actions. They may purchase information, invoke paid APIs, or initiate blockchain payments within delegated tasks. Recent protocols such as AP2, x402, ERC-8004, and XAIP address authorization, payment, identity, and execution evidence for agent interactions \cite{sok,ap2,x402,erc8004,xaip}. However, they do not, by themselves, determine whether a proposed paid action remains admissible given the state and preceding outcomes of a delegated task. 

Consider a principal delegating the task: \emph{Assess whether blockchain entity X presents elevated risk. Purchase external analysis when useful. Do not spend more than 10 units.} The principal defines the objective and constraints but not a fixed execution path. An agent may first purchase a transaction-history enrichment from a service, conclude that the result is insufficient, and then purchase a reputation analysis. Without further checks, this flexibility can lead to inconsistencies across economic interactions. For example, a second service purchase may be individually authorized and within budget, yet redundant after an equivalent service already succeeded. Other inconsistencies include purchases after task completion, payments assigned to the wrong action, and evidence reused across actions or task instances. 

Avoiding these inconsistencies requires evaluating proposed economic actions against delegated intent, current task state, and preceding outcomes. Related work on stateful governance addresses authorization under changing policy states \cite{provenact,apex}, and payment protocol analyses identify binding and correspondence across interaction stages as security requirements~\cite{sok,formalpayments,x402attacks}. This paper addresses these requirements through a persistent task instance that records autonomous economic interactions and admits proposed actions under delegated constraints, lifecycle state, and previous outcomes. DLT state and committed off-chain artifacts enable independent reconstruction of the recorded task history and verification of its state progression, object bindings, and admission under the committed policy, without relying on the agent's private execution logs. 

The lifecycle relates a delegated intent to runtime-selected actions and their corresponding payments and evidence. A Lifecycle Controller evaluates proposed actions in the task context. References in committed objects bind admitted actions to their corresponding payments and evidence. Ordered task transitions and commitments are recorded on the DLT, while complete objects remain off-chain. This provides a shared, persistent task record across independently operated participants.

Three research questions guide the study:

\begin{description}[style=multiline,leftmargin=4.2em,labelwidth=3.6em,itemsep=2pt,parsep=0pt,topsep=2pt]
\item[\textbf{RQ1}] \textbf{Lifecycle control.} Can lifecycle-aware checks distinguish admissible from contextually invalid economic actions across multiple autonomous decisions while preserving runtime action selection?
\item[\textbf{RQ2}] \textbf{Lifecycle verifiability.} Can a verifier reconstruct the recorded lifecycle and independently check structural consistency and admission against the committed policy and preceding recorded outcomes?
\item[\textbf{RQ3}] \textbf{Feasibility.} What on-chain gas cost and observed confirmation latency does lifecycle tracking introduce for autonomous paid-service interactions?
\end{description}

First, this paper contributes a task-level lifecycle linking repeated action--payment--evidence cycles to a persistent delegated intent, with admission based on task state and preceding outcomes.
Second, it develops an architecture separating autonomous planning, policy admission, payment execution, DLT recording, off-chain storage, and independent verification, with explicit trust
boundaries. Third, it implements and evaluates the approach using an LLM planner, x402, and Base Sepolia, examining context-dependent admission, object integrity, independent reconstruction and policy replay, transaction overhead, and interoperability with an external x402 service. A separate payment test validates x402 requirements before signing and independently verifies an ERC-20 transfer. The overall contribution is the integration of existing payment
mechanisms with task-level admission, verifiable bindings across
economic interactions, and independent checks of recorded decisions.

The remainder of this paper is organized as follows. Section~\ref{ii} reviews related work. Section~\ref{iii} introduces the lifecycle model, and Section~\ref{iv} presents the architecture and protocol. Section~\ref{v} reports the evaluation, Section~\ref{vi} discusses the findings and
limitations, and Section~\ref{vii} concludes.

\section{Background and Related Work}\label{ii.-background-and-related-work}
\label{ii}

\subsection{Agent Payments, Evidence, and Stateful Control}\label{a.-agent-payments-evidence-and-stateful-control}

Zhang \emph{et al.}'s SoK organizes blockchain agent-to-agent payments into discovery, authorization, execution, and accounting and identifies weak intent binding, misuse under valid authorization, payment-service decoupling, limited accountability, and consistency across states as open challenges \cite{sok}.

Recent work addresses binding, authorization, and state within agent payments. TessPay proposes a verify-then-pay architecture that binds delegated intent, execution evidence, settlement, and a tamper-evident audit trail for agentic commerce \cite{tesspay}. Jiang \emph{et al.} formally analyze the payment lifecycles of x402, MPP, ACP, and AP2 and derive security principles concerning authorization, state constraints, and stage correspondence \cite{formalpayments}. Li \emph{et al.} identify concrete attacks on x402 involving authorization, binding, replay protection, and a web layer, including experiments on Base Sepolia and live endpoints \cite{x402attacks}. In contrast to these interaction-level analyses, the persistent task instance considered here may contain several such interactions and make later actions conditional on earlier outcomes.

AP2 v0.2 secures agent-performed payments through checkout and payment mandates and deterministic verification, while the commerce workflow that constructs those objects and agent-to-agent delegation remain outside its current scope \cite{ap2}. x402 v2 standardizes payment requirements, authorization, verification, and settlement for paid resources, without client-side budget constraints \cite{x402}. AEPP combines discovery, payment, execution, and receipts for paid agent tasks \cite{aepp}. These protocols can therefore provide authorization or settlement evidence for an individual transition without defining the complete lifecycle of the task in which it occurs.

Identity and execution evidence are complementary concerns. ERC-8004 defines identity, reputation, and validation registries and treats payments as orthogonal \cite{erc8004}. XAIP receipts specify signed, content-minimizing records of individual tool calls, however, aggregation and reactive policy remain deployment concerns \cite{xaip}. Such artifacts can serve as policy inputs or evidence objects within the task lifecycle without changing its abstraction.

Stateful governance directly addresses authorization against evolving policy state. Peng and Wu identify stale authorization in concurrent agentic systems and propose policy-state serializability and the Provenact runtime \cite{provenact}. APEX demonstrates policy-governed paid API access with replay resistance \cite{apex}. Here, the shared task instance binds intent, multiple economic actions, settlement references, evidence, and lifecycle state through DLT commitments.

\subsection{Processes, Instance Tracking, and Attestation}\label{b.-blockchain-instance-tracking-and-attestation}

Blockchain-based process execution supports coordinating tasks among distributed participants that act according to a prescribed schema or model without relying on a central authority \cite{weber2016}. Instance tracking \cite{zharer} registers and tracks individual workflow instances by content-based identifiers of the successive execution states according to off-chain model and state representations. Attestation~\cite{attest} enhances the off-chain storage by a protocol for registering, storing, and retrieving files from a resilient storage network, where content-based IDs provide integrity and retrieval from multiple sources and protocols such as IPFS.

These approaches show how blockchains can represent and track execution states over time, with instance tracking and attestation supporting verifiable off-chain storage that is distributed and resilient. Their shared, immutable, and traceable blockchain records support transparent auditing by multiple participants. They can operate under a threat model in which participants could otherwise tamper with logs or underlying data, e.g., as discussed in \cite{almeida2025}.

Table~\ref{tab:positioning} positions this work relative to related approaches. This work combines (1) authorization, settlement, and correspondence within individual economic interactions from payment protocols and their analyses, (2) admission under evolving policy state from stateful governance, and (3) shared instance state and verifiable content commitments from instance tracking and attestation. At the level of tasks, runtime-selected actions are checked against intent, lifecycle state, and prior outcomes. An admitted action is bound to its corresponding payment and evidence, thereby associating it with a recorded economic effect and execution results. DLT state and content commitments enable independent reconstruction of the task history and verification of its recorded-policy admissibility.

\begin{table*}[t]
\caption{Positioning by lifecycle properties.}
\label{tab:positioning}
\centering
\scriptsize
\renewcommand{\arraystretch}{1.12}
\setlength{\tabcolsep}{3.0pt}
\begin{tabularx}{\textwidth}{@{}p{0.18\textwidth} p{0.17\textwidth} >{\centering\arraybackslash}X >{\centering\arraybackslash}X >{\centering\arraybackslash}X >{\centering\arraybackslash}X >{\centering\arraybackslash}X@{}}
\toprule
\textbf{Approach} & \textbf{Unit} & \textbf{Task state} & \textbf{History admission} & \textbf{Payment binding} & \textbf{Evidence binding} & \textbf{Verification scope} \\ 
\midrule
AP2 \cite{ap2} & Payment mandate & Outside scope & Outside scope & Explicit & Outside scope & Interaction \\ 
x402 \cite{x402} & Paid request & Outside scope & Outside scope & Explicit & Outside scope & Interaction \\ 
XAIP \cite{xaip} & Tool-call receipt & Outside scope & Outside scope & Outside scope & Explicit & Call \\ 
Stateful governance \cite{provenact,apex} & Policy effect & Explicit & Explicit & Outside scope & Outside scope & Policy state \\ 
DLT instance tracking \cite{zharer,attest} & Model or data instance & Explicit & Model-governed & Outside scope & Commitment-based & Instance \\ 
TessPay \cite{tesspay} & Verify-then-pay transaction & Outside scope & Outside scope & Explicit & Explicit & Transaction \\ 
This work & Delegated economic task & Explicit & Explicit & Explicit & Explicit & Task history \\ 
\bottomrule
\end{tabularx}
\end{table*}

\section{Task-Level Economic Lifecycle}\label{iii.-task-level-economic-lifecycle}
\label{iii}

This paper proposes a task instance for one execution of a delegated intent, a lifecycle for its state and accepted-transition history, and a transition for one admitted economic interaction represented by action, payment, and evidence objects. Terminal finalization is treated separately as a state update. With these distinctions, the model must support context-dependent admission, bind economic effects to admitted actions, preserve ordered task state, and permit later reconstruction from DLT commitments and the corresponding off-chain objects.

\subsection{Objects and Task State}\label{a.-objects-and-task-state}

Let a principal delegate an Intent \(I=(g,C)\), where \(g\) is the goal and \(C\) contains constraints such as budget, permitted services, and permitted providers. At economic step \(t\), the planner proposes \(A_t=(op,provider,service,params,value)\), where \texttt{provider} and \texttt{service} are catalog identifiers and \texttt{value} is a task-level budget amount. For an admitted paid Action, the Payment and resulting Evidence are
\[
\begin{aligned}
P_t=(&actionId,payer,payee,amount,\\
&settlementRef,protocol,network),\\
E_t={}&(instanceId,actionId,result,outcome,receiptRef).
\end{aligned}
\]

\texttt{payee} is the logical provider identifier, \texttt{amount} uses the same task units as \texttt{A\_t.value}, and \texttt{receiptRef} is optional. Complete Intent, Action, Payment, and Evidence objects remain off-chain. Their canonical representations are instead referenced through content identifiers. Let \(id(X)=h(X)\) be the content identifier of the canonical representation of \(X\), and write \(a_t=id(A_t)\), \(p_t=id(P_t)\), and \(e_t=id(E_t)\). These identifiers serve as the content commitments recorded on the DLT.

We represent task context by \(L=(\iota,I,M,s,H)\), where \(\iota\) is \texttt{instanceId}, \(M\) the lifecycle-state model, \(s\) the current task state, and \(H\) the ordered history of accepted economic transitions. The configured history-aware policy function \(\Pi\) is kept separate from \(L\) and evaluates proposed Actions against this context. Before transition \(t\), the relevant context is \(L_{t-1}\), with state \(s_{t-1}\) and history \(H_{t-1}\). In the prototype, a committed instance starts in \texttt{Active} and progresses to \texttt{Completed}, \texttt{Failed}, or \texttt{Revoked} terminal states. Paid transitions remain \texttt{Active} to \texttt{Active}, while terminal finalization is recorded separately.

This representation makes admission depend on the lifecycle prefix. For example, a reputation request may be admissible after an insufficient history result and inadmissible after reputation analysis has already succeeded.

\subsection{Admission, Binding, and Transition Validity}\label{b.-admission-binding-and-transition-validity}

For an Action proposed in context \(L_{t-1}\), policy output is \(\Pi(L_{t-1},A_t)\in\{permit,deny\}\). Admission is

\[
\begin{aligned}
admit_t\equiv{}&enabled_M(s_{t-1},A_t)\\
&\land auth_I(A_t,H_{t-1})\\
&\land[\Pi(L_{t-1},A_t)=permit].
\end{aligned}
\]

The three terms separate distinct admission checks. \texttt{enabled\_M} enforces lifecycle-state and operation constraints, \texttt{auth\_I} enforces delegated provider, service, and cumulative-budget constraints, and \(\Pi\) adds history-dependent rules such as denying an equivalent service after prior success. The prototype evaluates all three in one deterministic Policy Evaluator.

For an accepted economic transition

\[
T_t=(s_{t-1},A_t,P_t,E_t,s_t),
\]

the binding relation is

\[
\begin{aligned}
bound_t\equiv{}&(P_t.actionId=a_t)\land(E_t.actionId=a_t)\\
&\land(E_t.instanceId=\iota)\\
&\land(P_t.payee=A_t.provider)\\
&\land(P_t.amount=A_t.value)\\
&\land(E_t.receiptRef=\bot\;\lor\\
&\qquad E_t.receiptRef=P_t.settlementRef).
\end{aligned}
\]

Before recording a transition, the Lifecycle Controller enforces the Action, instance, payee, and amount bindings and, when \texttt{receiptRef} is present, its correspondence with \texttt{settlementRef}. The standalone verifier later rechecks these relations against the committed artifacts. Reuse of a settlement reference is rejected at runtime so that one recorded settlement cannot satisfy several transitions. Let \(fresh_t\) therefore mean that \texttt{P\_t.settlementRef} has not appeared in \(H_{t-1}\). Then

\[
\begin{aligned}
valid_t\equiv{}&admit_t\land bound_t\land fresh_t\\
&\land allowed_M(s_{t-1},s_t),
\end{aligned}
\]

where \texttt{allowed\_M} is the lifecycle-state transition relation. If \(valid_t\) holds, the accepted transition \(T_t\) is appended to \(H_{t-1}\), yielding \(H_t\), and the next context becomes \(L_t=(\iota,I,M,s_t,H_t)\). The corresponding DLT record is
\[
R_t=(\iota,n_t,s_{t-1},a_t,p_t,e_t,s_t),
\]

with a monotone transition index \(n_t\) (zero-based in the prototype). Any change to a committed Action, logical Payment field, or Evidence changes the corresponding identifier.

\subsection{Verification Properties}\label{c.-verification-properties}

Runtime admission decides whether an economic effect may occur. In a separate post-run verification, the Independent Verifier reconstructs the recorded lifecycle from DLT commitments and committed off-chain objects. It independently re-evaluates the admission conditions \(enabled_M\), \(auth_I\), and \(\Pi\) for each transition against the preceding recorded history, using the committed policy and pinned evaluator. For each recorded transition, artifact integrity requires the recomputed Action, Payment, and Evidence identifiers to match \(R_t\), cross-object binding requires \(bound_t\), and trace consistency requires ordered indices and matching previous and next states. Verification also checks the Intent commitment against the instance record and the current on-chain task state. For finalized runs, it can additionally verify the finalization transaction receipt.

A history is auditable when its committed objects, bindings, transition sequence, and current task state are consistent. If \texttt{settlementRef} is a ledger transaction, the verifier can also check transaction existence and successful receipt status. Together, these checks establish structural consistency and policy admissibility of the recorded lifecycle. A separate ERC-20 audit additionally verifies transfer properties for observed settlements. Provider-result authenticity and the translation of natural-language intent remain distinct assurances.

These bindings detect Evidence substitution across task instances or Actions and Payment substitution across different Actions. Evidence contains \texttt{instanceId}, and both Payment and Evidence bind to \texttt{actionId}. Evidence from another task instance or Action therefore produces an \textit{instance mismatch} or \textit{action mismatch}. A Payment associated with a different Action leads to an \textit{action mismatch}.

\subsection{Trust Model and Assumptions}\label{d.-trust-model-and-assumptions}

Participating organizations may not trust one another's mutable local histories. The selected DLT is therefore assumed to provide an agreed ordering and sufficiently final state, together with the usual assumption of cryptographic hash collision resistance. Reconstruction additionally requires access to the committed off-chain objects: withholding them can prevent verification, whereas modification after commitment is detectable under the hash assumption.

Runtime admission trusts the Lifecycle Controller to execute the configured logic. A controller can nevertheless censor a proposal, refuse progress, or perform an out-of-band action that is not represented by the lifecycle. DLT recording does not prevent these behaviors. Instead, the DLT makes recorded task state and commitments publicly checkable. Out-of-band effects remain outside the lifecycle, while inconsistently recorded transitions are detectable from committed objects and state. On-chain enforcement covers controller authorization, transition order, and lifecycle state. Semantic admission remains outside the contract.

Paid services are not assumed to be semantically truthful. A service can return incorrect data and still produce internally consistent Evidence. The verifier takes the committed Intent and controller-assembled Evidence as recorded inputs. Principal authorization and provider-result provenance are separate from the commitment checks. For ERC-20 settlements, a separate verification procedure checks transaction receipts and token-transfer logs against trusted network, asset, payer, recipient, and amount parameters. Provider attestation, signed execution receipts, durable payment recovery, replicated artifact storage, and privacy-preserving commitments are not assumed by the design, although they remain compatible extensions.

\section{Architecture and Prototype}\label{iv.-architecture-and-prototype}
\label{iv}

\subsection{System Structure}\label{a.-system-structure}

\begin{figure*}[t]
\centering
\includegraphics[width=0.8742\textwidth]{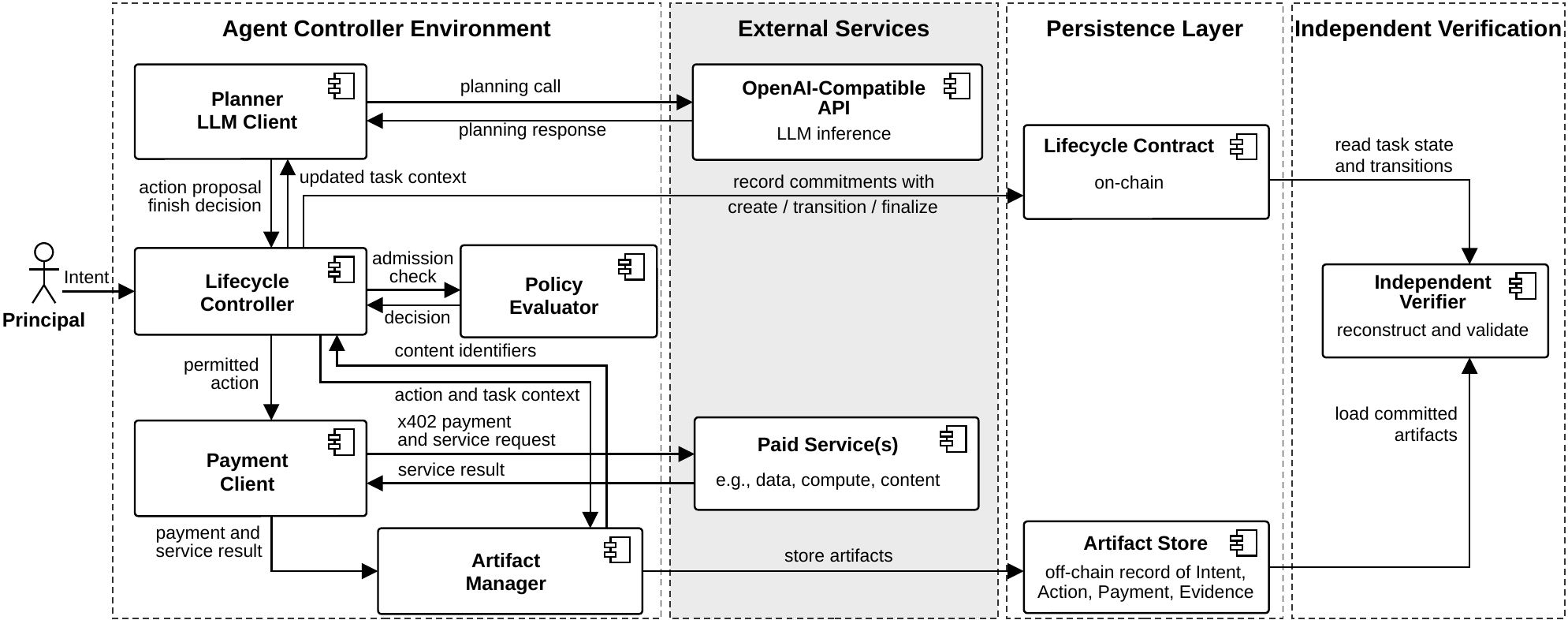}
\caption{Component architecture with four deployment and responsibility zones.}
\label{fig:architecture}
\end{figure*}

Fig.~\ref{fig:architecture} separates the system into four responsibility domains. Runtime control resides in the trusted \textit{Agent Controller Environment}, which contains the \textit{Planner LLM Client}, \textit{Lifecycle Controller}, \textit{Policy Evaluator}, \textit{Payment Client}, and \textit{Artifact Manager}. From this environment, the system interacts with \textit{External Services}, comprising an OpenAI-compatible LLM API and paid services. Persistence is divided between the on-chain \textit{Lifecycle Contract} and the off-chain \textit{Artifact Store}. Independent reconstruction is performed by the \textit{Independent Verifier}, which operates outside the controller environment. Delegated Intent enters the runtime through the Lifecycle Controller.

The Lifecycle Controller resolves economic parameters from the trusted catalog, obtains the Policy Evaluator's decision, and coordinates payment and artifact persistence. A paid service controls its response and settlement interface. For later verification, the Lifecycle Contract and Artifact Store provide the lifecycle records and corresponding committed content checked by the Independent Verifier.

\subsection{Execution and Verification Procedure}\label{b.-execution-and-verification-procedure}

Execution begins when the Lifecycle Controller creates a task instance and commits identifiers for the Intent, lifecycle-state model, and policy. The Planner LLM Client can then propose an Action, which the Policy Evaluator evaluates against the current task context by computing \texttt{admit\_t}. A denied proposal causes no economic effect. If the Action is permitted, the Payment Client invokes the selected paid service, after which the Artifact Manager stores Action, Payment, and Evidence and returns their content identifiers. Once the required bindings have been checked, the Lifecycle Controller records the transition commitments on the DLT. When settlement is uncertain or a service response fails after payment, the Payment Client avoids automatic retries and reports the outcome for reconciliation. The resulting Evidence, or a denial outcome, is returned to the Planner LLM Client as updated task context for any subsequent proposal. When no further economic Action is required, the task instance is finalized separately as \texttt{Completed}, \texttt{Failed}, or \texttt{Revoked}.

\begin{figure*}[t]
\centering
\includegraphics[width=0.98\textwidth]{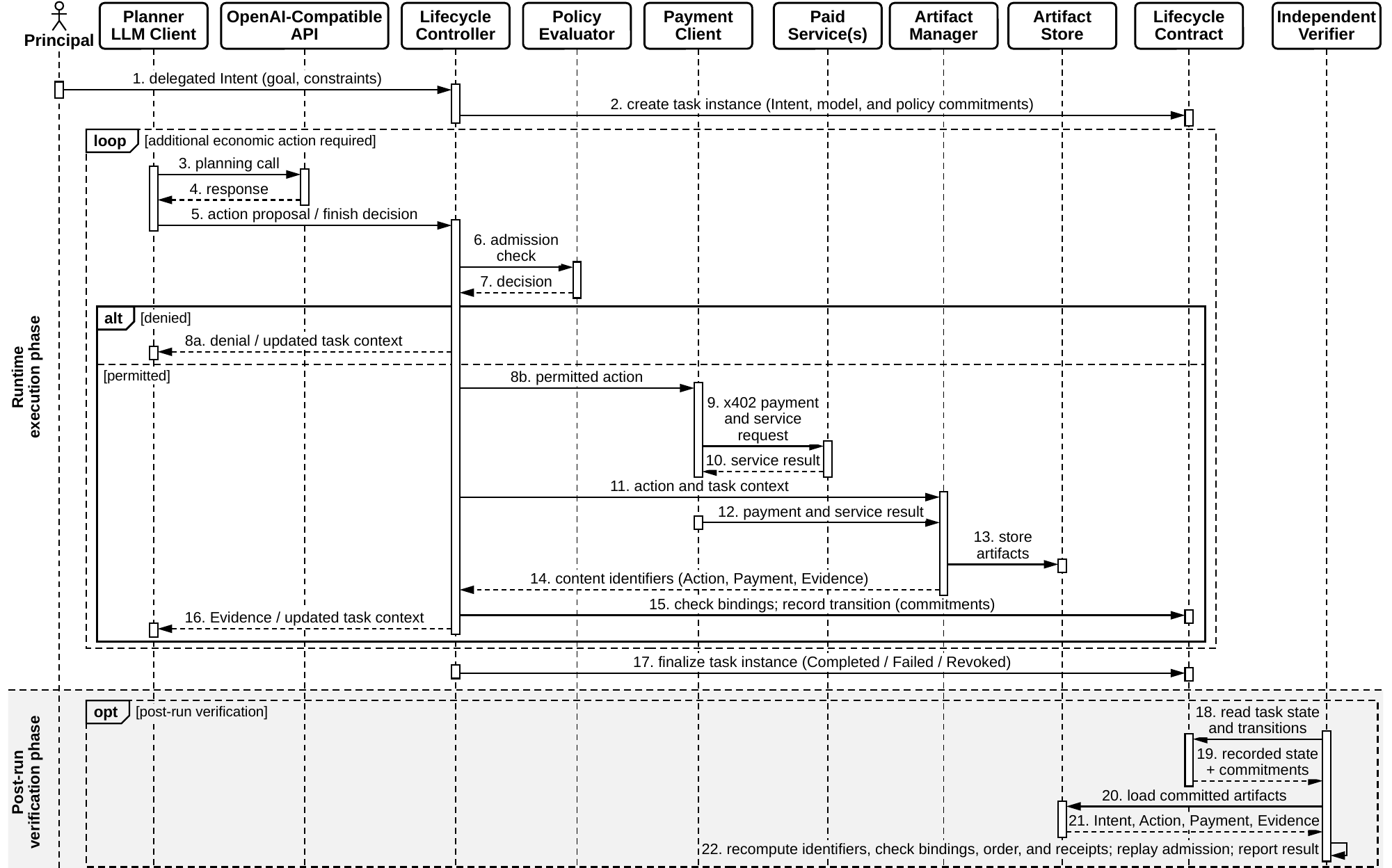}
\caption{Sequence diagram of task-instance execution and post-run verification.}
\label{fig:protocol}
\end{figure*}

Fig.~\ref{fig:protocol} depicts this sequence. Once execution has ended, post-run verification starts from the task-instance identifier and the artifact bundle exported from the Artifact Store and does not rely on the planner's private reasoning trace. The Independent Verifier reads the public lifecycle records, recomputes content identifiers, checks object bindings and state ordering, and independently replays admission against the committed policy and preceding recorded outcomes. Settlement references are checked separately.

\subsection{Prototype Implementation}\label{c.-prototype-implementation}

For evaluation, the prototype uses a demonstration task that assesses whether a target blockchain entity presents elevated risk through paid external analysis under a 10-unit budget. Four services are advertised to the planner: transaction history (1 unit), reputation (2), graph analysis (3), and forensics (6). One experimental budget unit corresponds to 0.01 USDC in the controlled x402 services. Action \texttt{value} and Payment \texttt{amount} use these lifecycle budget units. Before authorizing payment, the Payment Client checks the selected x402 payment requirement against trusted scheme, network, asset, recipient, and amount parameters, converting budget units into atomic token units. Only matching requirements are authorized. To isolate lifecycle behavior from provider-analysis quality, the controlled services return deterministic outputs.

The planner uses the OpenAI Responses API with strict function calls \cite{openai}. Its tool interface permits selection of an advertised provider-service pair or completion of the task. Economic parameters are not generated by the planner: deterministic application code resolves the endpoint, price, wallet, protocol parameters, and raw blockchain calls. Consequently, the LLM Client can select among advertised services but cannot directly set economic terms. Once admitted, the Action becomes the input to deterministic execution.

Paid access uses x402 v2 \texttt{exact} on Base Sepolia (\texttt{eip155:84532}) \cite{x402,base}. The resulting x402 settlement transaction identifier is stored in the Payment field \texttt{reference}, corresponding to \texttt{P\_t.settlementRef}. Evidence copies the same identifier into \texttt{receipt\_ref}. To derive the content commitments, off-chain objects are serialized as canonical JSON with sorted keys and no insignificant whitespace and then hashed with SHA-256. Each task instance additionally includes a random nonce in its identifier derivation so that independent executions do not reuse an identifier. On-chain persistence is provided by a \texttt{LifecycleTracker} Solidity contract, which stores Intent, lifecycle-model, and policy hashes, current state, transition count, creator address, and per-transition commitments for Action, Payment, and Evidence. Only the creating Lifecycle Controller can append transitions or finalize the corresponding task instance.

The implementation used Python 3.13.15 with \texttt{openai} 3.13.0, \texttt{x402} 2.22.0, \texttt{web3} 7.16.0, \texttt{eth-account} 0.14.0, and Foundry \texttt{forge} v1.8.1. For the evaluated runs, the configured LLM was \texttt{gpt-5.6-sol}. The Lifecycle Contract was deployed on Base Sepolia (chain ID 84532) at \texttt{0xE27e67da9D39aF51D778648E50EE2182C5B2D680}. The implementation includes a deterministic test suite and a standalone Independent Verifier. Independent verification requires the exported non-secret artifact bundle and public RPC access, but neither the payment wallet key nor model-provider credentials. Implementation, experiment artifacts, and reproduction material are available at \url{https://github.com/fhaer/Verifiable-Task-Lifecycles-for-Autonomous-Economic-Agents}.

\section{Evaluation}\label{v.-evaluation}
\label{v}

\subsection{Evaluation Design}\label{a.-evaluation-design}

Evaluation addresses the three research questions separately and adds an interoperability check outside the controlled provider environment. For RQ1, five controlled cases T1--T5 test lifecycle admission. T6 is a separate post-recording artifact-integrity case. RQ2 evaluates independent lifecycle reconstruction and recorded-policy admission replay, including a structurally consistent but policy-inadmissible history, from public Lifecycle Contract state and committed off-chain artifacts. For RQ3, five end-to-end testnet runs measure gas consumption, fees, confirmation latency, and runtime-path variation. A further run with an independently operated x402 service examines interoperability across the provider boundary. Gas usage and effective gas price are obtained from transaction receipts. Confirmation latency is measured from submission until receipts are available. A sample of five runs is used to characterize the implemented workflow.

\subsection{Lifecycle Control (RQ1)}\label{b.-lifecycle-control-rq1}

For RQ1, a request-local control serves as the comparison. It checks delegated provider and service authorization and cumulative task budget, but does not represent terminal lifecycle state or prior service outcomes. Comparing it with the lifecycle controller therefore isolates the effect of task history. It could further be combined with related stateful governance systems \cite{provenact,apex}. Table~\ref{tab:cases} summarizes the five RQ1 admission cases and the separate T6 post-recording integrity case.

\begin{table}[h]
\caption{Lifecycle-control and integrity cases.}
\label{tab:cases}
\centering
\scriptsize
\setlength{\tabcolsep}{3.2pt}
\begin{tabularx}{\columnwidth}{@{}c X c c c@{}}
\toprule
\textbf{ID} & \textbf{Scenario} & \textbf{Local} & \textbf{Lifecycle} & \textbf{Exp.} \\
\midrule
T1 & Valid first service purchase & P & P & P \\
T2 & Exceeds remaining task budget & D & D & D \\
T3 & Repeat equivalent service after success & P & D & D \\
T4 & Fallback after insufficient result & P & P & P \\
T5 & Paid action after task completion & P & D & D \\
T6 & Evidence modified after recording & -- & Det. & Det. \\
\bottomrule
\end{tabularx}
\par
\vspace*{4pt}
\noindent
\parbox{\columnwidth}{\scriptsize\textit{Note:} Local = request-local baseline, Exp. = expected result, P = permit, D = deny, Det. = modification detected, -- = not applicable.}
\end{table}

Observed outcomes matched expectations in all six cases. For T1 and T2, request-local authorization and budget checks are sufficient. T3 and T5 expose the effect of task history: each proposed transaction remains individually authorized and affordable, but prior success or terminal state makes the economic effect invalid in context. T4 shows the complementary case, where an insufficient earlier result leaves a fallback Action admissible. Separate from these RQ1 admission cases, T6 detects a post-recording modification of Evidence. Additional tests reject Payment substitution across Actions, detect Payment modification, and prevent the planner from setting economic terms directly.

\subsection{Independent Verification (RQ2)}\label{c.-independent-verification-rq2}

For RQ2, the Independent Verifier checked a separate two-transition task instance against the deployed Lifecycle Contract on Base Sepolia and an exported non-secret artifact bundle. It reconstructed the ordered transition records, recomputed the Intent, Action, Payment, and Evidence commitments, checked cross-object bindings and task state, and confirmed successful transaction-receipt status for both referenced settlements. Verification completed with \texttt{verified=true} and no issues.

In an additional adversarial Base Sepolia experiment, two transitions with simulated Payment and Evidence objects were committed under a new task instance. The first recorded prefix passed both structural consistency checks and independent admission replay. After a policy-equivalent service was recorded following a successful outcome, structural consistency still passed, while replay against the committed policy rejected the second transition (index~1) as redundant. 

This demonstrates that the Independent Verifier detects policy-inadmissible transitions within structurally consistent recorded histories. 

\subsection{DLT Feasibility (RQ3)}\label{d.-dlt-feasibility-rq3}

\begin{table*}[t]
\caption{Base Sepolia lifecycle-contract overhead across five end-to-end runs.}
\label{tab:overhead}
\centering
\footnotesize
\begin{tabular}{@{}l r r r r r r@{}}
\toprule
\textbf{Operation} & \textbf{$n$} & \textbf{Mean gas} & \textbf{Gas range} & \textbf{Mean latency (ms)} & \textbf{Median (ms)} & \textbf{Mean fee (ETH)} \\
\midrule
\texttt{createInstance} & 5 & 115,877.8 & 115,873--115,885 & 533.452 & 485.884 & $7.120\times10^{-7}$ \\
\texttt{recordTransition} & 8 & 145,316.5 & 145,303--145,327 & 288.904 & 267.642 & $8.870\times10^{-7}$ \\
\texttt{finalizeInstance} & 5 & 29,649.8 & 29,645--29,657 & 385.312 & 250.037 & $1.808\times10^{-7}$ \\
\bottomrule
\end{tabular}
\end{table*}

Five end-to-end runs using the LLM planner, x402, and Base Sepolia created and finalized five task instances and recorded eight paid transitions. Table~\ref{tab:overhead} reports transaction-receipt measurements. Across 18 lifecycle transactions, total gas consumption was 1,890,170. At 1.6 paid transitions per task on average, this corresponds to 378,034 gas per task. Measured lifecycle fees totaled approximately \texttt{1.156e-5} ETH (\texttt{2.312e-6} ETH per run), and summed confirmation time averaged 1.381 s per task. These values characterize the Base Sepolia experiment without considering fiat cost or latency on other networks. 

Small variation in gas use reflects the fixed-size transition record. For a task with \(k\) accepted paid transitions, the measured means give
\vspace{-8pt}

\[
G(k)\approx 115{,}877.8 + 145{,}316.5k + 29{,}649.8\;\text{gas}.
\]

Thus on-chain cost scales approximately linearly with the number of accepted transitions, not with provider-result size. At the observed mean \(k=1.6\), transition recording contributes about 61.5\% of lifecycle gas, creation 30.7\%, and finalization 7.8\%. 

Across five runs, spending ranged from 2 to 3 budget units (mean 2.6), and two runtime-selected paths occurred. Two runs purchased reputation directly. Three first purchased history and, after an \texttt{insufficient} result, purchased reputation. Transition counts were 1, 2, 2, 1, and 2. This variation confirms that the lifecycle accommodates different Action sequences under the same task configuration.

\subsection{External-Provider Interoperability}\label{e.-external-provider-interoperability}

A further run used an independently operated x402 sanctions-screening service on Base Sepolia. Its x402 v2 challenge led to a one-unit payment (0.01 test USDC) and a JSON response. The prototype preserved that response as Evidence, bound it to the admitted Action and Payment, recorded the transition, and finalized the task instance on the deployed Lifecycle Contract. A separate invocation of the Independent Verifier returned \texttt{verified=true} and confirmed successful receipt status and the finalization receipt at block 46,840,327.

This run demonstrates interoperability with a paid service outside the controlled provider environment. In a separate live x402 v2 payment test of the same service, the Payment Client matched the offered requirement against trusted network, token, recipient, and price parameters (10,000 atomic units, or 0.01 test USDC). A locally constructed one-atomic-unit price mismatch was rejected before signing. One paid request succeeded, and an independent verification confirmed an ERC-20 transfer of the expected token, payer, recipient, and amount (Base Sepolia transaction \texttt{0x2024b...f575c}, block 58,334,968).

\section{Discussion}\label{vi.-discussion}
\label{vi}

\subsection{Interpretation of the Results}\label{a.-interpretation-of-the-results}

For RQ1, the results show that the lifecycle admits paid Actions under delegated constraints, task state, and preceding outcomes without pre-defined execution paths. An individually authorized and affordable purchase can become inadmissible after an equivalent service succeeds or after task completion. An insufficient result can instead permit an alternative service. Task-level admission thus governs runtime-selected economic actions beyond authorization of individual requests.

For RQ2, independent reconstruction checks two properties of the recorded history. Content identifiers, object bindings, and transition ordering establish structural consistency. Replay against the committed policy checks whether each recorded Action was admissible given preceding outcomes. The adversarial experiment shows that a structurally consistent transition can nevertheless violate task policy. This extends instance tracking \cite{zharer} from reconstructing committed states to checking admission of recorded economic transitions.

\subsection{Granularity, Cost, and Data Placement}\label{b.-granularity-cost-and-data-placement}

The RQ3 measurements expose a trade-off between audit granularity and on-chain overhead. Recording each accepted transition makes the order and commitments of economic actions visible in a shared state, with cost increasing approximately linearly with task length. Batching or terminal anchoring could reduce transaction count but would delay intermediate visibility and require inclusion and ordering proofs. Fixed-size commitments keep gas use independent of provider-result size and limit public disclosure, but reconstruction requires the off-chain artifacts. Storing complete objects on-chain would increase fees, disclosure, and schema coupling. Synchronous confirmation establishes shared state before the next paid Action. Asynchronous anchoring would reduce blocking time but require reconciliation of later transitions.

\subsection{Distribution of Trust}\label{c.-distribution-of-trust}

The Lifecycle Contract enforces recording authorization, transition order, and terminal state. The controller performs runtime admission. Independent replay checks recorded decisions under the committed policy and pinned evaluator, without accepting the controller's admission decision as evidence. This verifies admissibility of the reconstructed history, not that every economic action was recorded. The principal does not sign the committed Intent, and Evidence is assembled without a provider signature. Authorization of the encoded delegation, service-result provenance, and completeness of execution therefore require additional evidence. 

Settlement introduces a separate trust boundary. The Payment Client checks x402 requirements against trusted economic terms before authorization, and an ERC-20 audit verifies transfer properties for observed settlements. Payment, service delivery, and lifecycle recording are not atomic: a transfer may succeed despite a failed service response or recording operation. At the application level, the client avoids automatic retries after uncertain outcomes. 

\subsection{Applicability and Limitations}\label{d.-applicability-and-limitations}

The DLT is relevant when principals, agent operators, providers, and auditors require a common task history without granting one party authority to modify prior records \cite{almeida2025}. Examples include paid web services, inter-organizational workflows, or legal and compliance tasks. Using existing payment protocols, the task lifecycle governs the admission of paid interactions and their recorded consequences under shared constraints.

The controlled experiments isolate lifecycle behavior, and the independent x402 service tests protocol interoperability. In the adversarial admission experiment, simulated payment references are used. The independently verified ERC-20 transfer belongs to a separate payment test. In the evaluation, one controller and task class were tested, which does not establish general network or planner performance. Multi-controller coordination, authenticated delegation and provider Evidence, and privacy-preserving artifact storage remain areas for further work.

\section{Conclusion}\label{vii.-conclusion}
\label{vii}

This paper presents a task-level lifecycle for autonomous economic
agents that purchase external services using payment protocols such as x402. The lifecycle extends individual paid service interactions with persistent task state and admission under delegated constraints. It relates Intent, Action, Payment, and Evidence within a task instance. The Lifecycle Controller resolves economic parameters from a trusted catalog and evaluates proposed Actions against task state and preceding outcomes. Agents can thus select services at runtime according to intermediate results, without a predefined execution sequence.  

The prototype integrates x402 payments, an EVM Lifecycle Contract, and content-addressed off-chain artifacts. The contract maintains task state and records ordered commitments to Actions, Payments, and Evidence. The Independent Verifier reconstructs the recorded history, checks object integrity and bindings, and evaluates admission against the committed policy and preceding outcomes. Payment requirements are checked against trusted economic terms before authorization, and ERC-20 transfers can be verified independently from settlement records. The evaluation shows that lifecycle admission accounts for the results of preceding service interactions, allowing alternative actions after insufficient results and preventing redundant purchases. Independent verification further distinguishes structurally consistent records from histories that violate the committed policy. Together with payment-term validation and settlement verification, these properties extend the assurances of individual payment protocols to the context of delegated tasks. The approach enables adaptive economic interactions under persistent task-level constraints and provides a shared basis for examining their recorded execution across organizational boundaries. 

\section*{Acknowledgment -- AI Use Disclosure}
OpenAI's ChatGPT assisted with phrasing, editing tasks, and proofreading. All content was reviewed and approved by the author, who takes full responsibility for the final manuscript.
\balance
\bibliographystyle{IEEEtran}
\bibliography{references}
\end{document}